\documentclass[letter]{aa}     

\usepackage{graphicx}
\usepackage{txfonts}
\usepackage{lipsum}
\usepackage{subcaption}         
\usepackage{lscape}             
\usepackage{placeins}           
                                
\usepackage{comment} 
\usepackage{hyperref}

\begin{document}

\title{The ALMaQUEST Survey}

\subtitle{XVIII. A tight link between Balmer-decrement-derived optical depth and molecular gas: The role of a variable $\alpha_{\rm CO}$}

%
%
%

\author{
Alice Concas\inst{1,2,3}\corrauth{alice.concas@sns.it}
\and
Sara L. Ellison \inst{4}
\and
Lihwai Lin\inst{5}
\and
Hsi-An Pan\inst{6}
\and
Simone Bianchi\inst{3}
\and
Edvige Corbelli\inst{3}
\and
Leslie Hunt\inst{3}
}

\institute{
Dipartimento di Fisica, Universit\`a di Cagliari, Monserrato University Campus, 09042 Monserrato (CA), Italy
\and
Scuola Normale Superiore, Piazza dei Cavalieri 7, 50126 Pisa, Italy
\and
INAF -- Osservatorio Astrofisico di Arcetri, Largo E. Fermi 5,
50125 Firenze, Italy
\and
Department of Physics and Astronomy, University of Victoria, Finnerty Road, Victoria, British Columbia, V8P 1A1, Canada
\and
Institute of Astronomy and Astrophysics, Academia Sinica, Taipei 10617, Taiwan
\and
Department of Physics, Tamkang University, No.151, Yingzhuan Road, Tamsui District, New Taipei City 251301, Taiwan
}

   \date{Received September 30, 20XX}

 
\abstract
{The Balmer decrement is a widely available tracer of dust extinction that correlates with molecular gas surface density on kiloparsec scales. However, molecular gas estimates from CO observations depend on the uncertain CO-to-H$_2$ conversion factor, $\alpha_{\rm CO}$, which varies with local physical conditions.}
{In this Letter, we investigate whether adopting a spatially varying $\alpha_{\rm CO}$ strengthens the relation between Balmer-decrement-derived effective V-band optical depth ($\tau_V^{\rm eff}$) and molecular gas surface density ($\Sigma_{\rm mol}$) and whether this relation can provide a more accurate empirical calibration for estimating molecular gas surface densities from optical spectroscopy alone on kiloparsec scales.}
{Using the ALMA-MaNGA QUEnching and STar formation (ALMaQUEST) survey, we derived $\tau_V^{\rm eff}$ from the Balmer decrement and inferred $\Sigma_{\rm mol}$, from CO(1--0) observations, using a spatially varying $\alpha_{\rm CO}$ that depends on the local gas-phase metallicity and stellar surface density. We compared the resulting $\tau_V^{\rm eff}$--$\Sigma_{\rm mol}$ relation with that obtained assuming a constant Milky Way $\alpha_{\rm CO}$.}
{Adopting a variable $\alpha_{\rm CO}$ yields a tighter $\tau_V^{\rm eff}$--$\Sigma_{\rm mol}$ relation, reducing the rms scatter from $0.30$ to $0.22$ dex. We derived a new resolved empirical calibration relating $\tau_V^{\rm eff}$ to $\Sigma_{\rm mol}$ and validated it using the independent EDGE--CALIFA survey, where it recovers $\Sigma_{\rm mol}$ with a scatter of {$\sim0.18$} dex.}
{$\tau_V^{\rm eff}$ inferred from the Balmer decrement provides an accurate predictor of $\Sigma_{\rm mol}$. Once calibrated, the resulting relation implicitly accounts for environmental variations in $\alpha_{\rm CO}$ and provides $\Sigma_{\rm mol}$ estimates without requiring metallicity or stellar surface density as additional inputs. It therefore provides a practical empirical method for estimating spatially resolved $\Sigma_{\rm mol}$ from optical spectroscopy, without requiring direct CO observations.}


   \maketitle
\nolinenumbers

\section{Introduction}\label{intro}

Molecular gas is the primary reservoir for star formation in galaxies and is commonly traced through CO emission. Converting the observed CO intensity, $I_{\rm CO}$, into molecular gas surface density, $\Sigma_{\rm mol}$, requires the adoption of a CO-to-H$_2$ conversion factor, $\alpha_{\rm CO}$ \citep[see][for reviews]{Bolatto2013, SchinnererLeroy2024}. However, obtaining spatially resolved CO observations
{for large galaxy samples (order of $10^4$--$10^5$ galaxies)} remains observationally expensive {in terms of telescope time}\footnote{{For example, KILOGAS required 49.7 h of ALMA 12-m Array time to observe $\sim500$ galaxies
(see https://kilogas.space/).}}. At the same time, current and forthcoming large spectroscopic surveys are providing rest-frame optical spectra for unprecedented numbers of galaxies across cosmic time. Maximising the information that can be extracted from optical spectroscopy is therefore increasingly important, motivating the development of alternative methods to constrain molecular gas content without direct CO observations.

In Concas et al. (2026), we showed that the {effective}\footnote{{Following Concas et al. (2026) and \citet{Calzetti2001}, we denote the optical depth inferred from the Balmer
decrement as $\tau_V^{\rm eff}$. Its relation to the true dust optical depth,$\tau_V$,
depends on the relative geometry of dust and emitting sources.}} V-band optical depth, $\tau_V^{\rm eff}$, inferred from the Balmer decrement is tightly correlated with $\Sigma_{\rm mol}$ on kiloparsec scales in star-forming regions. We derived an empirical $\tau_V^{\rm eff}$--$\Sigma_{\rm mol}$ calibration that predicts $\Sigma_{\rm mol}$ with a root mean square (RMS) scatter of $\sim0.30$ dex. The observed relation is sub-linear, deviating from the expectation for a foreground-screen geometry. We identified two possible, non-mutually exclusive explanations for this behaviour: a complex distribution of dust, molecular gas, and emitting regions, and spatial variations in the CO-to-H$_2$ conversion factor. In this Letter, we explore the latter possibility.

The assumption of a universal $\alpha_{\rm CO}$ represents a major uncertainty in molecular gas estimates from CO. Both theoretical models and observations indicate that $\alpha_{\rm CO}$ may vary with local ISM conditions \citep[e.g.][]{Bolatto2013,Sandstrom2013,Chiang2024, SchinnererLeroy2024}. At low metallicity, reduced dust shielding increases the fraction of H$_2$ residing outside the CO-emitting region, leading to higher $\alpha_{\rm CO}$ \citep[e.g.][]{Wolfire2010,Bolatto2013}. Conversely, $\alpha_{\rm CO}$ decreases in high-surface-density and starburst environments, where changes in gas temperature, density, and dynamics enhance the CO emissivity per unit molecular gas mass \citep[e.g.][]{Downes1998,Bolatto2013, Sandstrom2013,Chiang2024}. Spatial variations in $\alpha_{\rm CO}$ may therefore affect both the shape and scatter of the observed $\tau_V^{\rm eff}$--$\Sigma_{\rm mol}$ relation. 

In this Letter, we revisit the resolved $\tau_V^{\rm eff}$--$\Sigma_{\rm mol}$ relation derived by Concas et al. (2026) for the ALMA-MaNGA QUEnching and STar formation (ALMaQUEST) survey (\citealt{Lin2019,Ellison2024}), adopting the spatially varying $\alpha_{\rm CO}$ {prescription of \citet{Bolatto2013} as our fiducial model among the different formulations currently available (see, \citealt{SchinnererLeroy2024}).} This formulation accounts for both the metallicity-dependent contribution of CO-dark molecular gas and the decrease in $\alpha_{\rm CO}$ in high-surface-density environments. We test whether it reduces the scatter relative to a constant Milky Way $\alpha_{\rm CO}$ and we derive a new empirical calibration to estimate $\Sigma_{\rm mol}$ from the Balmer-decrement-derived optical depth.

{Section~\ref{data} describes the sample and methods, Sections~\ref{results} and \ref{EDGE} present and test our $\tau_V^{\rm eff}$--$\Sigma_{\rm mol}$ calibration, and Section~\ref{conclusions} summarises our conclusions.} We assume a flat $\Lambda$CDM cosmology with $H_0=70$ km s$^{-1}$ Mpc$^{-1}$, $\Omega_M=0.3$, and $\Omega_\Lambda=0.7$, adopt a \citet{Salpeter1955} IMF, and use base-10 logarithms.

\section{Data and methods}\label{data}
We used the same ALMaQUEST sample and selection criteria as in Concas et al. (2026). Briefly, ALMaQUEST combines spatially resolved $^{12}$CO(1--0) observations from ALMA with optical integral-field spectroscopy from MaNGA \citep{Bundy2015}, matched to a spatial resolution of $\sim2.5''$ \footnote{{$\sim1.5$ kpc at $z\sim0.03$, with a range
of $\sim0.9$--$4.5$ kpc across the sample. Most spaxels,
however, are associated with galaxies at $z\lesssim0.04$,
corresponding to $\lesssim2.0$ kpc.}}. We focussed on 12,173 star-forming, {SF}, spaxels across 51 galaxies,
{classified as SF using the
demarcation of \citet{Kauffmann2003} in the
\citet*{Baldwin1981}
diagnostic diagram. We required S/N $\geq 5$ in
all emission lines,
together with S/N $>10$ in the Balmer decrement.} We used the CO(1--0) integrated intensity, $I_{\rm CO}$, together with spatially resolved emission-line fluxes and stellar properties from the PIPE3D analysis of the MaNGA data \citep{Sanchez2016a,Sanchez2016b,Sanchez2022}. {Neighbouring spaxels are not fully
independent due to the finite spatial resolution.}

We derived the V-band extinction from the Balmer decrement, assuming Case B recombination with an intrinsic $\mathrm{H}\alpha/\mathrm{H}\beta=2.86$ and the \citet{Cardelli1989} extinction curve, with $R_V=3.1$. The effective V-band optical depth can then be defined as
\begin{equation}
\tau_V^{\rm eff}\equiv\frac{A_V}{1.086},\qquad
A_V=\frac{2.5R_V}{k(\mathrm{H}\beta)-k(\mathrm{H}\alpha)}
\log\!\left[\frac{\mathrm{H}\alpha/\mathrm{H}\beta}{2.86}\right].
\end{equation}
with $k(\mathrm{H}\alpha)=2.53$ and $k(\mathrm{H}\beta)=3.61$. As in Concas et al. (2026), we corrected both $\tau_V^{\rm eff}$ and the molecular gas surface density for galaxy inclination using $\cos i=b/a$. Throughout the rest of the paper, we consider these deprojected face-on quantities.

{To account for spatial variations in the CO-to-H$_2$ conversion factor, we adopted the \citet{Bolatto2013} formulation as our fiducial model, while also testing the alternative prescriptions recommended by \citet{SchinnererLeroy2024} (see Appendix~A). Both approaches account for the metallicity dependence associated with CO-dark molecular gas and for the decrease in $\alpha_{\rm CO}$ expected in high-surface-density environments. In the \citet{Bolatto2013} formulation,} the latter correction formally depends on the total surface density, $\Sigma_{\rm total}$, which we approximate as $\Sigma_{\rm total}\simeq\Sigma_\star$. Under this assumption, the adopted prescription can be written as
\begin{equation}\label{alpha}
\alpha_{\rm CO} =
2.9 \exp\left(\frac{0.4}{Z'}\right)
\left\{
\begin{array}{ll}
\left(\dfrac{\Sigma_\star}{100\,M_\odot\,\mathrm{pc}^{-2}}\right)^{-0.5}
& \Sigma_\star \geq 100\,M_\odot\,\mathrm{pc}^{-2} \\[4pt]
1
& \Sigma_\star < 100\,M_\odot\,\mathrm{pc}^{-2},
\end{array}
\right.
\end{equation}
where $\alpha_{\rm CO}$ is given in units of $M_\odot,(\mathrm{K,km,s^{-1},pc^2})^{-1}$,
{$\Sigma_\star$ is the stellar mass surface density from the spatially resolved PIPE3D maps, and $Z'$ is the gas-phase metallicity relative to solar, derived using the O3N2 calibrator of \citet{Pettini2004}.\footnote{$Z'=10^{[12+\log(\mathrm{O/H})]-[12+\log(\mathrm{O/H})]\odot}$, adopting $[12+\log(\mathrm{O/H})]\odot=8.69$.}} For each spaxel, we derived the molecular gas surface density as
$\Sigma_{\rm mol}=\alpha_{\rm CO}I_{\rm CO}$.


   \begin{figure}
   \centering
   \includegraphics[angle=0,width=\hsize]{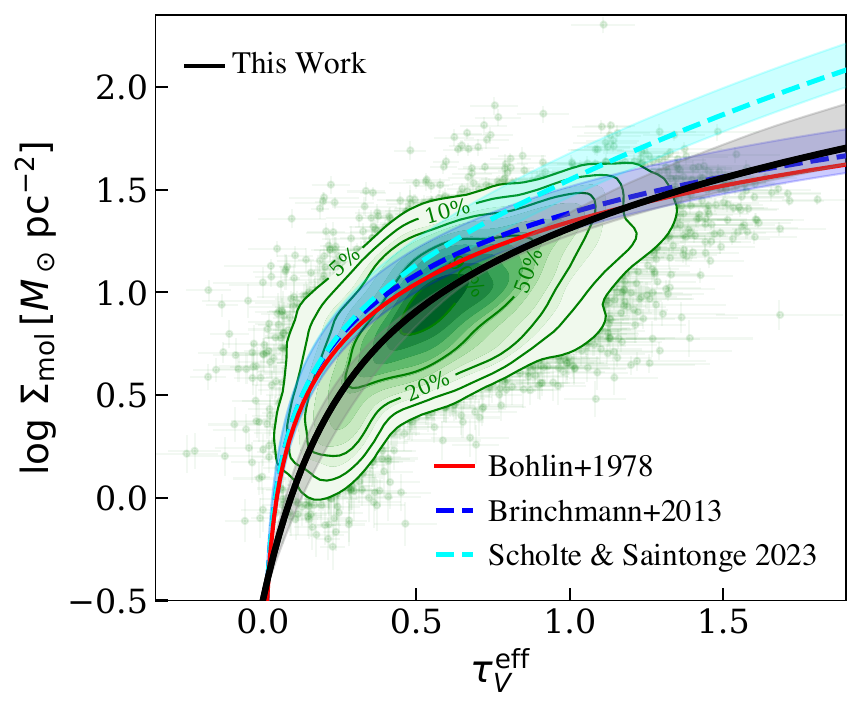}

\caption{Relation between face-on V-band optical depth, 
$\tau_V^{\rm eff}$, and molecular gas surface density, 
$\Sigma_{\rm mol}$, for star-forming spaxels in ALMaQUEST, assuming a 
variable $\alpha_{\rm CO}$. Green points show individual measurements, 
with contours enclosing 5, 10, 20, 50, and 90 per cent of the data 
density. Black solid line shows the best-fitting relation (Eq.~\ref{bestfit}), 
with the grey shaded region indicating its uncertainty. Red solid 
line shows the \citet{Bohlin1978} Milky Way relation, while the dashed 
blue and cyan lines show the \citet{Brinchmann2013} and 
\citet{ScholteSaintonge2023} models, respectively. These comparison 
relations refer to the total gas surface density (atomic + molecular).}
    \label{Fig1}
\end{figure}


   \begin{figure}
   \centering
   \includegraphics[angle=0,width=\hsize]{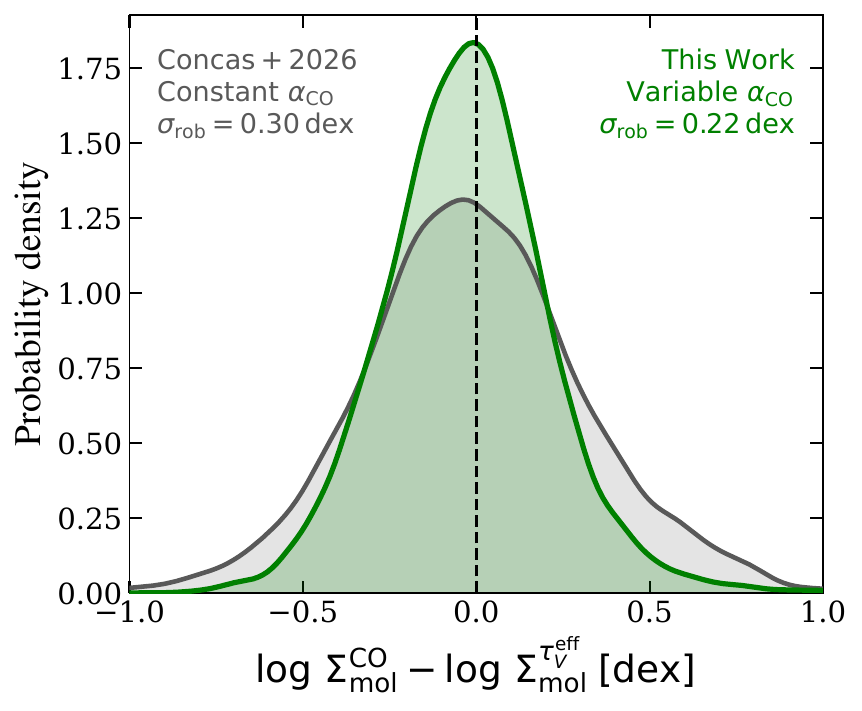}

\caption{Distribution of the residuals between the CO-based and
$\tau_V^{\rm eff}$-predicted molecular gas surface densities for the
ALMaQUEST star-forming spaxels. The grey distribution shows the
constant-$\alpha_{\rm CO}$ case from Concas et al. (2026), while the green
distribution shows the spatially varying $\alpha_{\rm CO}$ prescription
adopted in this work. The robust scatter decreases from $0.30$ to $0.22$ dex.
}
    \label{Fig2NEW}
\end{figure}

\section{A tight $\tau_{\rm V}^{\rm eff}$--$\Sigma_{\rm mol}$ relation}\label{results}
Figure~\ref{Fig1} shows the resolved relation between the observed effective V-band
optical depth, $\tau_V^{\rm eff}$,
and the molecular gas surface density, $\Sigma_{\rm mol}$, derived using the
spatially varying $\alpha_{\rm CO}$ prescription described in
Section~\ref{data}. We find a strong correlation between the two quantities (Pearson $r=0.68$; Spearman $\rho=0.67$), which persists over the full range of optical depths probed by the ALMaQUEST
{SF} spaxels.

{We fit the ALMaQUEST {SF} spaxels shown in
Fig.~\ref{Fig1} using orthogonal distance regression (ODR), accounting
for uncertainties in both $\tau_V^{\rm eff}$ and $\Sigma_{\rm mol}$.
We adopted the empirical form}
\begin{equation}\label{bestfit}
\log \Sigma_{\rm mol} =
a \log\left(1+\frac{\tau_V^{\rm eff}}{\tau_0}\right)
-\delta \exp\left(-\frac{\tau_V^{\rm eff}}{\tau_0}\right),
\end{equation}
which extends the relation adopted by Concas et al. (2026), recovered
for $\delta=0$. {Here, $\tau_0$ sets the turnover scale,
$a$ the high-$\tau_V^{\rm eff}$ slope, and $\delta$ the low-$\tau_V^{\rm eff}$
suppression. Since these parameters are strongly degenerate when fitted
simultaneously to individual spaxels, we constrained $\tau_0$
from the ridge of the observed distribution,
{defined as the locus of maximum density
along the $\log\Sigma_{\rm mol}$ axis at fixed
$\tau_V^{\rm eff}$ in the 2D kernel density
estimate (KDE). We binned the ridge in intervals of
$\Delta\tau_V^{\rm eff}=0.1$ and perform an ODR fit obtaining
$\tau_0=0.17$}.  
The parameter $\delta$ remains poorly constrained because of the broad distribution in $\Sigma_{\rm mol}$ at low $\tau_V^{\rm eff}$; we therefore adopted $\delta=0.50$.
{With $\tau_0=0.17$} and $\delta=0.50$ fixed, we fit only $a$ to the
individual spaxels.}

{To estimate the uncertainties, we performed a galaxy-level
bootstrap. For each realisation, galaxies were resampled with replacement.
The full procedure described above, including the reconstruction of
the KDE ridge, was repeated. The resulting distributions of $\tau_0$ and
$a$ were used to estimate their uncertainties. Our fiducial relation (Eq.~\ref{bestfit}) therefore
adopts
{$\tau_0=0.17^{+0.13}_{-0.05}$,}
$\delta=0.50$, and
{$a=1.57^{+0.64}_{-0.27}$}. The fiducial relation has an rms and a robust scatter\footnote{$\sigma_{\rm rob} = 1.4826 \times \mathrm{MAD}$, where $\mathrm{MAD}$ (Median Absolute Deviation) is defined as $\mathrm{median}(|\Delta - \tilde{\Delta}|)$, with $\Delta$ denoting the residuals and $\tilde{\Delta}$ their median.} of $0.25$ and $0.22$ dex, respectively.}

To quantify the improvement with respect to the constant-$\alpha_{\rm CO}$
case, Figure~\ref{Fig2NEW} compares the residual distributions obtained using
the relation from Concas et al. (2026; $\tau_0=0.45^{+0.12}_{-0.10}$ and
$a=3.61^{+0.59}_{-0.49}$) and the variable-$\alpha_{\rm CO}$ relation derived
here. For a consistent comparison, both residual distributions are computed
for the same ALMaQUEST {SF} spaxels. The adoption of a spatially
varying $\alpha_{\rm CO}$ narrows the residual distribution, reducing the
robust scatter from $0.30$ to $0.22$ dex, corresponding to a reduction of
approximately $27\%$.
{To assess whether this improvement is solely
driven by the narrower $\Sigma_{\rm mol}$ distribution,
we normalised the residual scatter by the total robust
scatter of $\log\Sigma_{\rm mol}$, finding a reduction of approximately $10\%$. Consistently, the Pearson and
Spearman correlation coefficients increase from
$0.62$ to $0.66$ and from $0.63$ to $0.66$,
respectively.}
{The variable-$\alpha_{\rm CO}$ prescription}
also substantially reduces the curvature towards high
$\tau_V^{\rm eff}$ found by Concas et al. (2026), bringing the relation
closer to the foreground-screen expectation. This indicates that variations
in $\alpha_{\rm CO}$ account for a significant fraction of the previously
observed departure, although dust-emitter geometry and radiative-transfer
effects may still contribute to the residual differences.

For comparison, Fig.~\ref{Fig1} also shows the relations of
\citet{Bohlin1978}, \citet{Brinchmann2013}, and
\citet{ScholteSaintonge2023}. These prescriptions refer to the total gas
surface density, including both atomic and molecular gas, whereas our
measurements trace only the molecular component. {We emphasise that these relations rely on different approaches and assumptions:
\citet{Bohlin1978} derived an empirical relation from UV absorption
measurements of HI and H$_2$ in the Milky Way, whereas
\citet{Brinchmann2013} and \citet{ScholteSaintonge2023} inferred gas surface densities by combining optical
spectroscopy with photoionisation modelling to constrain dust attenuation,
metallicity, and the dust-to-metal ratio.}
The differences with the \citet{Bohlin1978} and \citet{Brinchmann2013}
relations are largest at low $\tau_V^{\rm eff}$ and
$\Sigma_{\rm mol}\lesssim10$--$15,M_\odot,{\rm pc}^{-2}$,
where the atomic gas contribution is expected to become non-negligible
\citep[e.g.][]{Bigiel2008,Leroy2008}. Interestingly, the agreement improves
towards higher $\Sigma_{\rm mol}$, where the molecular phase is expected to
increasingly dominate the gas budget. {The convergence towards
these relations at high surface densities is particularly noteworthy given
the different observables, methodologies, and underlying assumptions.}
This behaviour is therefore consistent with the observed offset at low
surface densities being at least partly driven by the HI component missing
from our molecular gas measurements. {The comparison with
\citet{ScholteSaintonge2023} is somewhat different. Their total-gas
prescription is based on a model that separates the contributions from the
diffuse ISM and star-forming regions, and explicitly accounts for the
physical-scale dependence of the relation. 
At the physical scale probed by our data, this prescription predicts a
different shape from our empirical relation, particularly towards high
{$\tau_V^{\rm eff}$}. We further verified that this result persists when adopting
the alternative $\alpha_{\rm CO}$ prescriptions recommended by
\citet{SchinnererLeroy2024},
{yielding a robust scatter of
$\sigma_{\rm rob}=0.23$ dex},
although the quantitative calibration depends on the
specific formulation adopted (see Appendix A).

   \begin{figure}
   \centering
   \includegraphics[angle=0,width=\hsize]{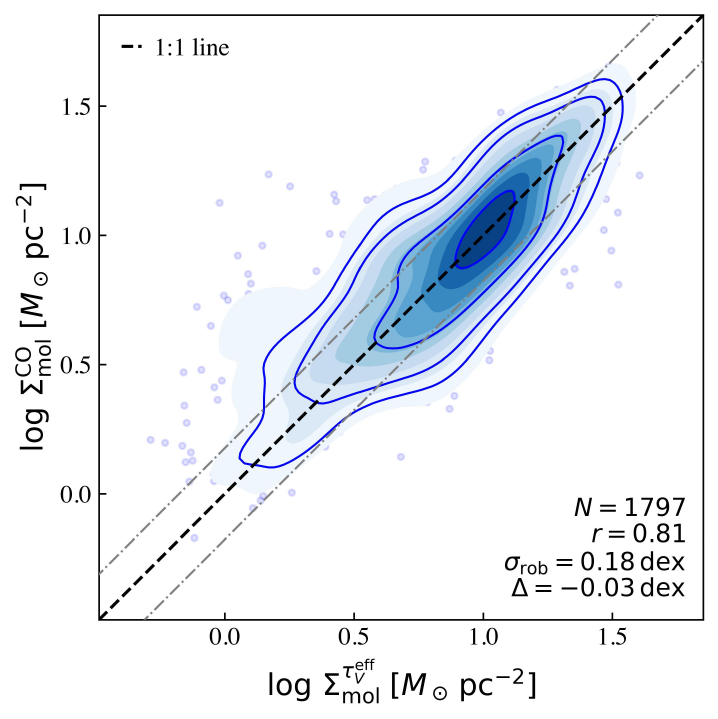}
\caption{Validation of the empirical $\tau_V^{\rm eff}$--$\Sigma_{\rm mol}$ relation using the independent EDGE--CALIFA survey. The x-axis shows $\Sigma_{\rm mol}$, inferred from $\tau_V^{\rm eff}$ using the ALMaQUEST calibration (Eq.~\ref{bestfit}), and the y-axis the CO(1--0)-based estimate. Black dashed line marks the one-to-one relation and the grey dot-dashed lines the $\pm\sigma_{\rm rob}$ scatter. Blue contours and points show the spaxel distribution and individual measurements. The inset reports statistical metrics quantifying the agreement
between the two estimates{, with $\Delta$ indicating their median offset.}}
              \label{Fig2}%
   \end{figure}

\section{Predicting $\Sigma_{\rm mol}$ from $\tau_V^{\rm eff}$}\label{EDGE}

To assess the predictive power of the empirical relation derived from
ALMaQUEST, we applied it to an independent sample of nearby EDGE--CALIFA
galaxies (\citealt{Bolatto2017, Wong2024}){, with spatially resolved
CO(1--0) and optical spectroscopy at $\sim1$ kpc scales.} As in the previous section, we derived $\Sigma_{\rm mol}^{\rm CO}$ using
the variable $\alpha_{\rm CO}$ prescription of \citet{Bolatto2013}
(Eq.~\ref{alpha}). For each {SF} spaxel, we independently predicted
$\Sigma_{\rm mol}^{\tau_V^{\rm eff}}$ from the Balmer-decrement-derived
$\tau_V^{\rm eff}$ using Eq.~\ref{bestfit}. Figure~\ref{Fig2} compares $\Sigma_{\rm mol}^{\tau_V^{\rm eff}}$ with
$\Sigma_{\rm mol}^{\rm CO}$. The agreement is remarkably good, with a
Pearson correlation coefficient of $r=0.81$, a median offset of
$-0.03$ dex, and a robust scatter of only $0.18$ dex around the
one-to-one relation.

Compared to the constant-$\alpha_{\rm CO}$ calibration presented by
Concas et al. (2026), the correlation coefficient increases from
$r=0.72$ to $r=0.81$, while the robust scatter decreases from
$0.28$ dex to $0.18$ dex. This substantial improvement demonstrates
that a significant fraction of the residual dispersion found in the
previous calibration originated from spatial variations in the
CO-to-H$_2$ conversion factor, rather than from the extinction tracer
itself. 

The remaining scatter likely reflects a combination of measurement
uncertainties and intrinsic physical variations. We also investigated
galaxy-to-galaxy variations in the residuals as a function of global
galaxy properties, including stellar mass, star-formation rate (SFR), specific SFR (sSFR),
gas-phase metallicity, and galaxy inclination. The median residual shows the strongest correlation
with sSFR, which remains significant after accounting for the covariance
with stellar mass and metallicity (partial Spearman
$\rho=-0.38$, $p=0.002$). This suggests a weak secondary dependence on
the global star-formation state of the galaxies, although its physical
origin remains unclear. Possible contributions include the atomic gas
component at low $\Sigma_{\rm mol}$, variations in the dust-to-gas ratio
and in the physical conditions regulating H$_2$ formation, and
departures from the effective-screen approximation due to the complex
geometry of dust and ionised gas (see Appendix~A of Concas et al. 2026). Despite these effects,
the relation predicts $\Sigma_{\rm mol}$ in the independent EDGE--CALIFA
sample with a scatter of only {$\sim0.18$} dex. This result demonstrates the potential
of the Balmer decrement as a proxy for molecular gas surface density on
resolved scales, even in the absence of direct CO observations.

\section{Conclusions}\label{conclusions}

We explored the impact of a spatially varying CO-to-H$_2$ conversion factor, $\alpha_{\rm CO}$, on the resolved
$\tau_{\rm V}^{\rm eff}$--$\Sigma_{\rm mol}$ relation in the ALMaQUEST survey. We adopted the \citet{Bolatto2013} formulation as our fiducial prescription, accounting for variations in both local metallicity and stellar surface density.

We find that accounting for the expected environmental variations in
$\alpha_{\rm CO}$ produces a significantly tighter
$\tau_{\rm V}^{\rm eff}$--$\Sigma_{\rm mol}$ relation than obtained
assuming a constant Milky Way conversion factor. The resulting empirical calibration predicts molecular gas
surface densities with a
{robust scatter of $\sigma_{\rm rob}\simeq0.22$ dex},
which decreases to $\sim0.18$ dex when applied to the
independent EDGE--CALIFA sample. Compared to the constant-$\alpha_{\rm CO}$ calibration
presented in Concas et al. (2026), this represents a substantial
improvement, indicating that spatial variations in $\alpha_{\rm CO}$
account for a significant fraction of the previously observed
dispersion.
{This result is robust against the specific choice of
the variable $\alpha_{\rm CO}$ formulation: adopting the alternative
prescription recommended by \citet{SchinnererLeroy2024} yields a
comparably tight relation (see Appendix A).}

Remarkably, despite the adopted $\alpha_{\rm CO}$ depending explicitly
on local metallicity and stellar surface density, these quantities are
not required as additional predictors. The Balmer-decrement-derived
optical depth alone retains sufficient information to recover the
molecular gas surface density with high accuracy, providing a simple
and efficient method to estimate resolved $\Sigma_{\rm mol}$ in large
optical spectroscopic surveys lacking direct CO observations. {A detailed
investigation of the residual scatter, including the role of the atomic
gas component and the effects of dust-emitter geometries, will be presented in a forthcoming paper.}
\begin{acknowledgements}
AC thanks Daniela Calzetti for valuable suggestions and stimulating discussions during her visit to INAF Arcetri Observatory. AC acknowledges support from the European Union under the Horizon Europe Marie Skłodowska-Curie Actions, Grant Agreement No. 101152973 (Panta Rhei){,
and from the Italian Ministry of University and Research through the Fondo Italiano per la Scienza (FIS 3 Starting Grant),
Project A-FORAS (FIS-2024-06160). L.L. and H.A.P. acknowledge support from the National Science and
Technology Council of Taiwan under grants NSTC 114-2112-M-001-041-MY3 and 113-2112-M-032-014-MY3,
respectively.}
\end{acknowledgements}

%

\bibliographystyle{aa} 
\bibliography{myLib}

\begin{appendix}
\nolinenumbers

{\section{Alternative $\alpha_{\rm CO}$ prescription}}
\label{app1}
{As a robustness test, we repeated our analysis adopting the alternative
$\alpha_{\rm CO}$ dependencies recommended by
\citet{SchinnererLeroy2024}. Specifically, we adopt the metallicity
dependence $\alpha_{\rm CO}\propto (Z/Z_\odot)^{-1.5}$ and the
stellar-surface-density dependence from \citet{Chiang2024}, such that}

\begin{equation}
\alpha_{\rm CO} =
\alpha_{\rm CO,MW}
\left(\frac{Z}{Z_\odot}\right)^{-1.5}
\left[
\frac{
\max\left(\Sigma_\star,100\,{\rm M_\odot\,pc^{-2}}\right)
}{
100\,{\rm M_\odot\,pc^{-2}}
}
\right]^{-0.25}.
\label{eq:alphaco_SL24}
\end{equation}

\noindent
{All other quantities, sample selections, and fitting procedures are kept
unchanged with respect to our fiducial analysis. The resulting $\tau_V^{\rm eff}$--$\Sigma_{\rm mol}$ relation has an rms
scatter of 0.26 dex and a robust scatter of 0.23 dex, compared to 0.24
and 0.22 dex, respectively, for our fiducial \citet{Bolatto2013}
formulation. The two prescriptions therefore yield comparably tight
relations, both improving over the constant Milky Way $\alpha_{\rm CO}$
case. This confirms that our main result is not specific to our fiducial
\citet{Bolatto2013} formulation, while the quantitative calibration
depends on the choice of $\alpha_{\rm CO}$.}


\end{appendix}
\end{document}